\documentclass[nonacm]{acmart}
\AtBeginDocument{%
  }

\setcopyright{acmlicensed}
\copyrightyear{2026}
\acmYear{2026}
\acmDOI{XXXXXXX.XXXXXXX}
\acmConference[CHI 2027]{Make sure to enter the correct
  conference title from your rights confirmation email}{May 10--14,
  2027}{Pittsburgh, PA}
\acmISBN{978-1-4503-XXXX-X/2018/06}

\usepackage{subcaption}
\begin{document}

\title{SeeNN Visualizer: A Holistic Way to Interpret Convolutional Neural Networks}

\author{Amina Izbassar}
\authornotemark[1]
\email{izbassaramina@gmail.com}
\orcid{1234-5678-9012}
\affiliation{%
  \institution{Visua Labs}
  \country{Brazil}
}

\author{Luis Vitor Zerkowski}
\email{luisvz@gmail.com}
\orcid{0000-0002-8631-358X}
\affiliation{%
  \institution{Visua Labs}
  \country{Brazil}
}

\authornote{Both authors contributed equally to this research.}

\renewcommand{\shortauthors}{Izbassar et al.}

\begin{abstract}

    While numerous interpretability pipelines exist to demystify Convolutional Neural Networks (CNNs), they primarily focus on static, post-hoc explanations or class-specific feature visualizations. Consequently, there remains a critical gap in tools that visually and interactively capture how individual convolutional kernels evolve holistically across training epochs, independent of specific target classes. To address this, we present SeeNN Visualizer, an open-source interactive visualization and interpretability pipeline designed to foster intuitive comprehension of CNN training dynamics. Drawing inspiration from established MLP interpretability frameworks, SeeNN Visualizer bridges traditional CNN interpretability techniques with novel temporal tracking. It integrates classic paradigms, enabling users to author custom inputs, witness real-time filter activations, and observe animated dimensionality-reduced representations of the latent space, with visual tracking of evolving kernels throughout training. By synthesizing these approaches, our system provides a comprehensive, dual-perspective experience of both inference and training, offering deeper insights into what a network learns as it learns.
    
\end{abstract}


\begin{teaserfigure}
    \center
    \includegraphics[width=0.92\textwidth]{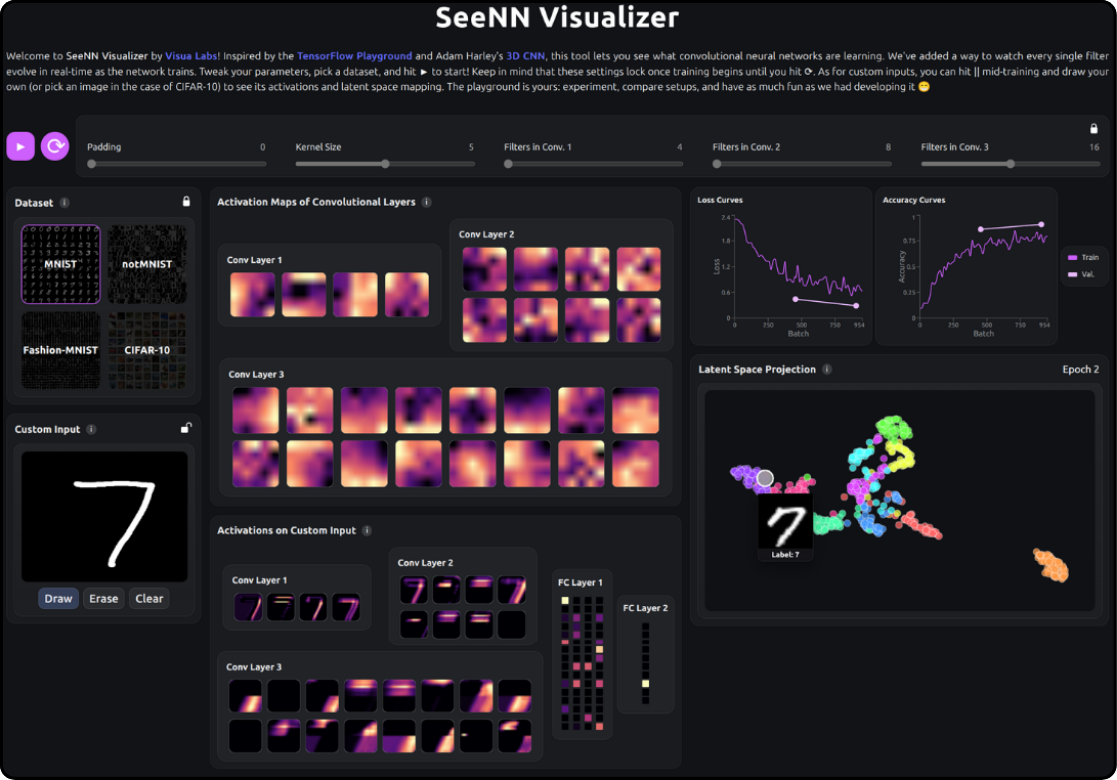}
    \captionsetup[figure]{labelfont=bf}
    \caption{\textbf{Overview of the SeeNN Visualizer interface. The website is captured visualizing a CNN trained on MNIST \cite{726791} for two epochs - default settings: 5×5 kernels, no padding, 4-8-16 filter architecture. The dashboard simultaneously illustrates the network's final learned kernels, training/validation metrics, and layer-by-layer activations (convolutional and fully connected) for a user-drawn digit "7". Additionally, the bottom-right panel displays a 2D projection of the test set latent space. The user's input is highlighted as a large grey marker nested within the correct class cluster (purple), as confirmed by the interactive tooltip of a neighboring data point.}}
    \Description{Overview of SeeNN Visualizer website.}
    \label{fig:teaser}
\end{teaserfigure}

\received{04 August 2026}

\maketitle

\section{Introduction}

    Artificial intelligence has profoundly transformed society. Machine learning, and deep learning in particular, now permeates everyday activities - from recommending movies in our free time to assisting with our work by writing code, conducting research, drafting text, and even diagnosing diseases. Despite this, there is still much we do not understand - or at least cannot easily intuit - about these ubiquitous systems \cite{guidotti2018surveymethodsexplainingblack}. Given their immense impact on our lives, it is only natural that we seek to comprehend how they operate. This understanding empowers us to make informed choices, grasp the extent of their influence, and decide whether or not to trust them \cite{ribeiro-etal-2016-trust}. From this need for transparency, the field of interpretability has emerged to address these critical challenges.

    Consequently, a diverse array of techniques has been developed to decode these neural network models. For classification tasks, efforts often focus on understanding the rationale behind specific classification decisions \cite{ribeiro-etal-2016-trust} and visualizing the features models learn for distinct classes \cite{olah2017feature}. For unsupervised tasks, researchers aim to visualize high-dimensional embeddings \cite{chang2025surveypotentialdimensionalityreduction} or identify which parts of the input most heavily influence embedding positions and semantics \cite{sundararajan2017axiomaticattributiondeepnetworks}. While these methods serve the crucial purpose of making systems more understandable, they often lack interactivity. They provide limited opportunities for users to engage with the system directly and observe what it is like for these networks to operate or learn in real time.

    To bridge this gap, human-computer interaction (HCI) efforts have also emerged. For instance, there are systems that allow users to adjust network parameters, experiment with architecture, modify input types, and visualize in real time what the neurons are learning and how these changes affect the output \cite{smilkov2017directmanipulationvisualizationdeepnetworks}. While these tools are remarkable, similar interactive visualizations are scarce for other architectures, such as convolutional neural networks (CNNs). Existing tools include simple interfaces that allow users to draw inputs and view output prediction probabilities \cite{cnnplayground}, visualizations demonstrating the convolution operation in real time \cite{Theisen_2022, sesen.ai}, and systems showing how a trained CNN is activated by an input to produce an output \cite{Wang_2021, harley2015isvc}. Despite being excellent projects, they still lack the fully interactive experience of observing the learning process as it happens, which is currently available for multi-layer perceptrons (MLPs).

    We developed the \textit{SeeNN Visualizer}\footnote{https://seenn-visualizer.netlify.app/} specifically to address this limitation. Building upon foundational research in the field, our system allows users to select multiple network parameters, including architectural changes, and choose different datasets. By initiating the training process, users can observe not only the network's performance as it learns but, most importantly, the real-time evolution of what the kernels in every convolutional layer are learning. Beyond this novel feature, we project the test dataset from the latent space into a 2D dimensional space to better visualize how training affects the model's perception and clustering of data. Finally, we integrate a pipeline for custom user inputs, enabling layer activation based on those inputs and projecting them into the lower-dimensional latent space. This provides users with a clearer grasp of how each kernel operates on an input and how the model perceives it. We believe this work is a natural complement to current efforts in the interpretability space. To help people develop a more holistic understanding and intuition of CNNs, we have deployed the system as a public website for interactive exploration and released it as open-source software \footnote{https://github.com/Visua-Labs/seenn\_visualizer}, allowing anyone to use it as a foundation for their own work.

\section{Background and Related Work}

    This section establishes the foundational concepts and prior work relevant to the field of neural network interpretability. Because our tool specifically visualizes the training dynamics of Convolutional Neural Networks (CNNs), we begin by introducing the CNN mechanics and their role in modern computer vision. We then survey the broader field of neural network interpretability, focusing on CNN-specific methods. Finally, we review existing visualization tools designed to analyze and explain the neural network predictions and the intermediate results that shape them.
    
    \subsection{CNNs}

    Convolutional neural networks represent a class of deep learning architectures specifically optimized for grid-structured data, such as images \cite{LeCun2015, oshea2015introductionconvolutionalneuralnetworks}. Unlike traditional Multi-Layer Perceptrons (MLPs) that rely solely on fully connected layers to compute activations, CNNs introduce convolutional layers. By leveraging the convolution operation, these layers are activated by local patterns and, in the later layers, spatial hierarchies, thereby enforcing a structural inductive bias well suited for structured visual inputs. Furthermore, CNNs incorporate pooling layers to downsample activations, which compresses spatial dimensions of the activation maps resulting from the convolutional layers, and reduces computational complexity by aggregating the activations. These architectures also make use of fully connected layers that map the extracted features to task-specific decisions, ultimately producing the target output labels \cite{LeCun2015}.

    The parameters of CNNs are organised as kernels in the convolutional layer.  Each kernel is a small learnable filter, typically of spatial dimensions 3 $\times$ 3 or 5 $\times$ 5, that slides across the input feature map computing dot products at every spatial location to produce a corresponding activation map. The number of positions the kernel skips between successive dot product computations is controlled by the stride parameter, which directly determines the spatial resolution of the resulting activation map \cite{oshea2015introductionconvolutionalneuralnetworks}. These layers generally employ multiple kernels in parallel, each specialising in detecting a distinct local pattern. The resulting activation maps constitute the given layer's output tensor, commonly referred to as a feature map.
    
    It is worth noting that all spatial positions within a single feature map share the same kernel weights, a concept known as weight sharing, which dramatically reduces the number of trainable parameters compared to fully connected layers. It also makes the network's feature detection invariant to the spatial position of the input pattern, meaning that the shifts in the input of the convolutional layer, are reflected in similar shifts of its' outputs. As the layers go deeper, these kernels form a compositional hierarchy: early layers tend to learn to respond to primitive features such as edges, corners and colour gradients, while deeper layers combine the simpler features of the previous layers and capture increasingly complex structures, including textures, object parts, and eventually semantic concepts. These features are what ultimately made CNNs such a popular architecture for image processing. However, despite this widespread idea of hierarchical organisation, precisely what each layer or kernel has learned, and why the network produces a given output, remains non-trivial to determine from the outputs alone.
    
    \subsection{Neural Networks Interpretability}
    As neural networks grow in complexity and number of trainable parameters, understanding the internal mechanics that drive their outputs became crucial, and developed into a research area of neural network interpretability. Interpretability methods aim to shed light on how models transform inputs into predictions, building trust, accountability, and improving the ability to diagnose failures and mitigate unintended biases. The research field broadly differentiates two approaches: active methods that build transparency into the model architecture by design, and passive (post-hoc) methods that analyse a already-trained model to extract explanations \cite{Zhang_2021}. Given that a large amount of high-performing models, including CNNs, are not inherently trained to be interpretable, post-hoc methods have received considerable attention, and CNNs in particular have inspired a rich body of dedicated interpretability techniques.
    
    \subsubsection{CNNs Interpretability}
    
    Several distinct methodologies have been developed to enhance the interpretability of CNNs. One common method involves analysing activation maps from convolutional layers to pinpoint which spatial regions of an input image trigger specific filters the most \cite{compvisexplainers}. This allows for localising the features that the network prioritises during inference. Similarly, feature visualisation techniques use optimisation algorithms directly in the image space to synthesize or alter an input image, forcing it to maximise the activation of targeted neurons or layers \cite{yosinski2015understandingneuralnetworksdeep}.
    
    Saliency maps provide another way to visualise model behaviour, typically falling into either perturbation-based or propagation-based categories. Perturbation methods work by repeatedly masking different parts of the input image and tracking how the network's output changes as a result. Propagation methods, on the other hand, map pathways backwards from a chosen output through the network layers \cite{compvisexplainers}.
    
    Apart from purely visual mapping, gradient-based techniques measure how sensitive the final prediction is to small changes in individual units or input regions. By calculating the gradient magnitude of the output relative to the input features, these methods highlight the specific data points that cause the most prominent changes in the prediction when perturbed \cite{springenberg2015strivingsimplicityconvolutionalnet}. Finally, network decomposition methods isolate specific layers, sub-networks, or components to evaluate exactly how much individual structural parts contribute to the final decision \cite{compvisexplainers}. The next section outlines the specific tools and methods that have been developed using the aforementioned approaches. 

    \subsection{Neural Networks Visualization Tools}
    
    One of the most prominent and widely used tools for gaining interactive insight into the inner workings of neural networks is \textit{TensorFlow Playground} \cite{smilkov2017directmanipulationvisualizationdeepnetworks}. This tool allows users to observe the training process of an MLP on four synthetic datasets in real time. Users can modify training parameters such as the activation function and learning rate, select which input features to use, and visualise how individual neurons and their weights influence the network's decision boundary and overall output. Similarly, several tools have been developed to improve interpretability for CNNs. The team at \textit{sesen.ai} \cite{sesen.ai} developed a convolution-visualizer tool that, given a set of kernel presets, allows the user to observe each dot product operation as a kernel slides over the input image. Users can select the kernels themselves, giving them the freedom to choose which patterns in the input image they would like to observe and what kind of information they would like to see reflected in the activation map. Though this tool is focused solely on the convolution operation, others provide a more comprehensive understanding of the whole network, with some limitations.
    
    For instance, \textit{CNN Explainer} \cite{Wang_2021} illustrates the activation maps of each convolutional layer, together with animating the process of dot product computation between the activations of the previous layers and the kernels of the network. In addition, it also depicts the outputs of ReLU and MaxPool operations being performed on the activation filters. \textit{Harley} \cite{harley2015isvc} introduced a tool that is analogous in its purpose to \textit{CNN Explainer} \cite{Wang_2021}, but with the activations of the convolutional layers fixed in 3D space. Finally, \textit{CNN Playground} \cite{cnnplayground} extends these ideas by incorporating class-specific attribution visualisations, highlighting regions of the input image that most strongly influence the model’s prediction, similar in spirit to gradient-based saliency methods such as Grad-CAM.
    
    The aforementioned visualisation tools provide complementary perspectives on the internal mechanisms of neural networks, each focusing on a slightly different aspect of CNN interpretability, with most of them using static weights of an already trained model. Inspired by the functionality that \textit{TensorFlow Playground} provides for MLPs, our work seeks to provide a similar interactive framework for visualizing and analyzing the training process of CNN. We extend the aforementioned approaches by integrating real-time monitoring of model kernels, learning metrics, and the clusters formed by embeddings of a set of data points generated using the evolving model weights throughout training. This enables users to observe both the progression of the training process and its impact on the structure of the embedding space. Furthermore, users can provide custom inputs at different stages of training and examine the corresponding activations and embeddings produced by the model. This interactive framework facilitates experimentation and provides deeper insight into the model's internal representations and the evolution of its outputs.

\section{System Design}

    In this section, we detail the architecture and user interface of the developed system. We outline each component’s functionality and the design rationale motivating its implementation. The evaluation of user interactions - specifically, how the system's practical usage compared to our initial design intentions - is reserved for Section \ref{findings}.

    \subsection{Interface Introduction}

        \begin{figure}[h]
            \center
            \includegraphics[width=0.92\textwidth]{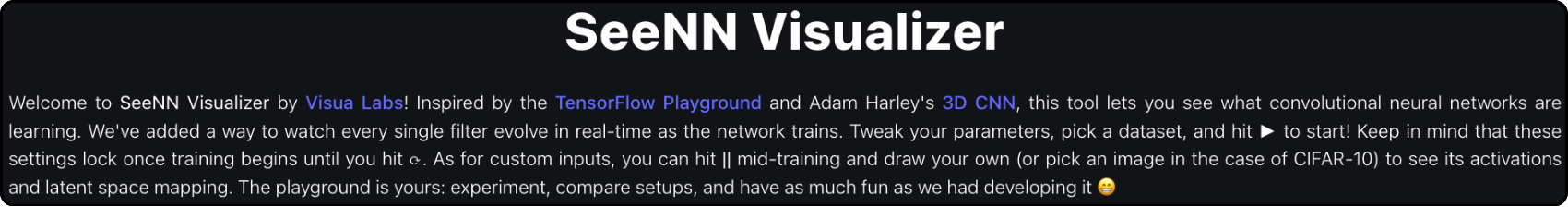}
            \caption{Tool title and Interface Introduction, providing a brief explanation of the tool's functionality.}
            \label{fig:intro}
        \end{figure}
    
        As illustrated in Figure \ref{fig:intro}, the interface opens with a title header and a brief introductory text. This section serves a dual purpose: first, to acknowledge the foundational projects that originally inspired our system \cite{smilkov2017directmanipulationvisualizationdeepnetworks,harley2015isvc}, and second, to provide essential scaffolding for the user. While we designed the interface to be as intuitive as possible, baseline knowledge regarding Convolutional Neural Networks (CNNs) varies significantly among users. Providing explicit initial guidance ensures the tool remains accessible to a broader audience.

    \subsection{Control Bar}
        \begin{figure}[h]
            \center
            \includegraphics[width=0.92\textwidth]{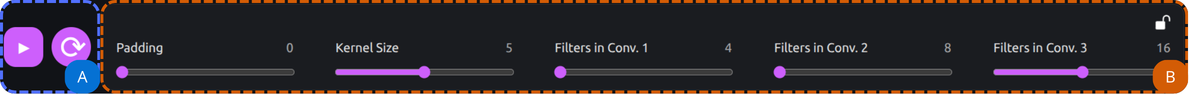}
            \caption{The view of the control bar before training is started. The training start/pause and restart buttons are presented in A, while parameter sliders for the model are contained in B.}
            \label{fig:control-bar}
        \end{figure}
    
        The primary interaction hub is the control bar, detailed in Figure \ref{fig:control-bar}, which dictates the system's operational state via Play/Pause and Restart buttons (Figure \ref{fig:control-bar} A). Crucially, these controls act as gating mechanisms that dynamically lock or unlock other interface components, thereby preventing conflicting user actions and preserving the learning flow. When training is active, core variables (network parameters, dataset selection) and custom input drawing are disabled. Pausing the network unlocks the drawing canvas, allowing users to sketch custom inputs and observe how the current network state processes novel data. However, architecture and dataset parameters remain locked to maintain consistency. To modify the dataset or network parameters, users must use the Restart button to reset the network weights entirely.
        
        To clearly communicate these interaction boundaries, a padlock icon appears in the top-right corner of any temporarily disabled module, as depicted in Figure \ref{fig:control-bar} B. This constraint-based design intentionally limits interface complexity. By forcing users to perform and evaluate one action at a time, we prevent cognitive overload and encourage a deliberate analysis of how specific actions impact the system.
        
        Adjacent to the state controls are parameter sliders (also visible in Figure \ref{fig:control-bar} B) that allow users to manipulate input dimensions (image padding, square kernel size) and network architecture (the number of filters per convolutional layer). These sliders empower users to experiment with system complexity and observe its real-time impact on learning dynamics, kernel feature extraction, and overarching visualizations.
        
        We purposefully calibrated the default settings to be conservative, ensuring the system runs smoothly even on lower-end CPU/GPU configurations. Our primary design goal is pedagogical - to transparently illustrate the learning process - rather than achieving state-of-the-art classification accuracy. Consequently, a lightweight network is sufficient and still yields reasonable baseline performances (\textasciitilde 85\% on MNIST \cite{726791}, \textasciitilde 75\% on notMNIST \cite{bulatov2011notmnist}, \textasciitilde 65\% on Fashion-MNIST \cite{xiao2017fashionmnistnovelimagedataset}, and \textasciitilde 45\% on CIFAR-10 \cite{Krizhevsky2009LearningML}). While our default configurations adhere to the standard CNN practice of increasing filter counts in deeper layers, the system affords users the flexibility to break this convention and freely explore alternative architectures.

    \subsection{Dataset Selection and Custom Input}

        As mentioned previously, our tool allows users to select the dataset on which the CNN will be trained. Dataset selection is performed by choosing the corresponding button in the interface grid. Four datasets are made available to the user: MNIST \cite{726791}, notMNIST \cite{bulatov2011notmnist}, Fashion-MNIST \cite{xiao2017fashionmnistnovelimagedataset}, and CIFAR-10 \cite{Krizhevsky2009LearningML}. While the first three datasets consist of grayscale images of size $28 \times 28$, CIFAR-10 contains RGB images of size $32 \times 32$. The datasets contain 65,000 samples for MNIST, 70,000 samples for Fashion-MNIST, 18,724 samples for notMNIST, and 60,000 samples for CIFAR-10. For each dataset, 500 samples are reserved as a test set for generating embedding representations, and 10\% of the remaining samples are used for monitoring validation metrics.

        \begin{figure}[h]
            \center
            \includegraphics[width=0.3\textwidth]{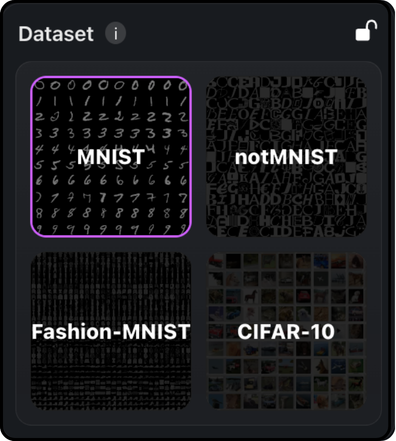}
            \caption{Dataset selection grid.}
            \label{fig:dataset-selection}
        \end{figure}
        
\begin{figure}[h]
            \centering
            \begin{subfigure}[t]{0.45\textwidth}
                \centering
                \includegraphics[width=0.8\textwidth]{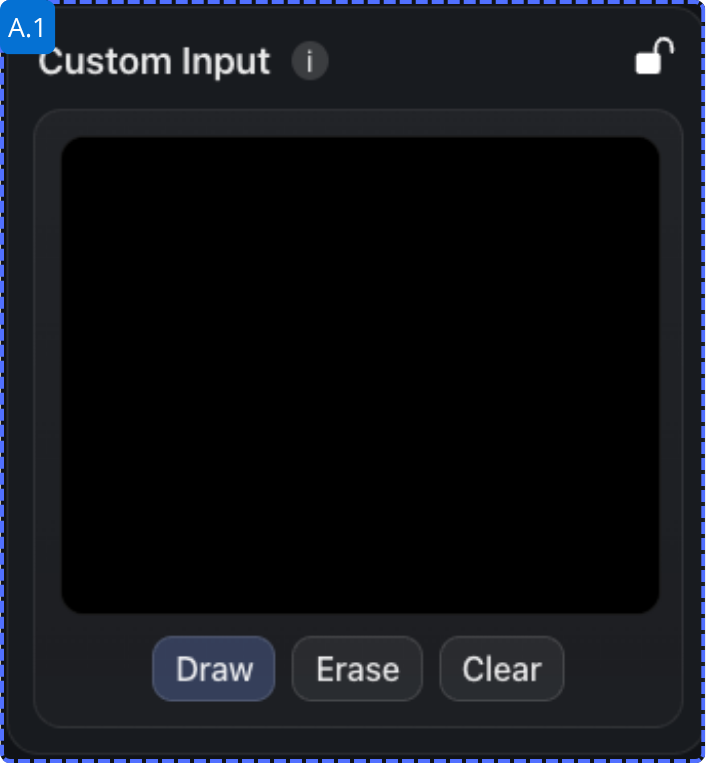}
                \caption{Canvas for drawing the custom input for MNIST, notMNIST and Fashion-MNIST.}
                \label{fig:custom-input-canvas}
            \end{subfigure}\hfill
            \begin{subfigure}[t]{0.45\textwidth}
                \centering
                \includegraphics[width=0.8\textwidth]{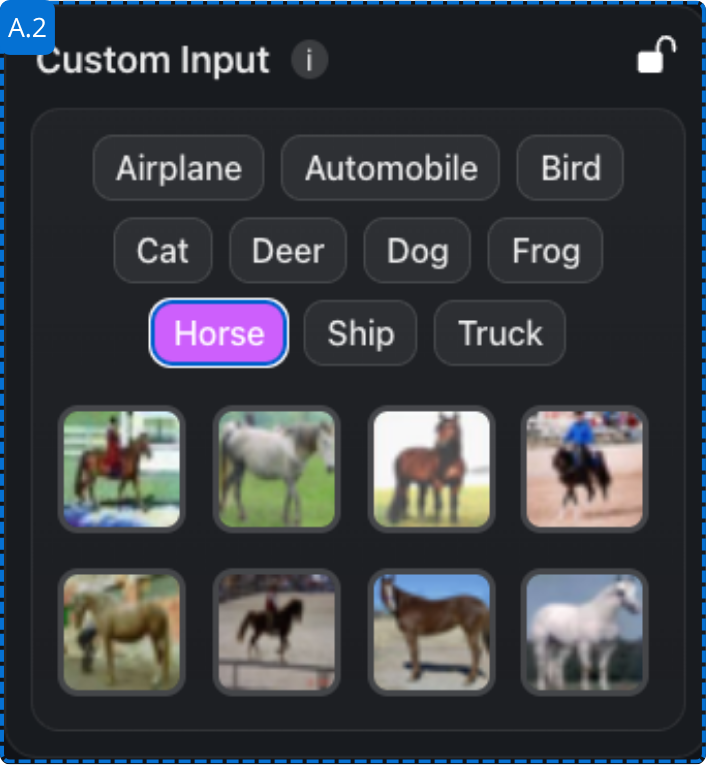}
                \caption{Sample custom input options for CIFAR-10. For each class, the user is presented with a choice of 8 images from the test set of the chosen class.}
                \label{fig:custom-input-buttons}
            \end{subfigure}
            \caption{The Custom Input module versions for different datasets. Figure \ref{fig:custom-input-canvas} shows the canvas where the user can draw their custom input, and \ref{fig:custom-input-buttons} illustrates the custom inputs that the user can choose from for the model trained on CIFAR-10.}
            \label{fig:custom-input}
        \end{figure}

        In addition to selecting the dataset, users can provide custom inputs to the model. Since all datasets except CIFAR-10 consist of grayscale images, custom samples for these datasets can be created by drawing white pixels on a black canvas as illustrated in Figure \ref{fig:custom-input-canvas}. The drawing canvas supports three self-explanatory modes: draw, erase, and clear. In contrast, creating realistic inputs for CIFAR-10 is considerably more challenging because the images are RGB and contain more complex visual content. Therefore, instead of a drawing canvas, users are provided with a selection of test images from each class of the dataset. Figure \ref{fig:custom-input-buttons} shows a sample of available test data for the highlighted class. To ensure consistency throughout the training process, both dataset selection and custom input mechanisms are disabled while training is in progress.

            

        

    \subsection{Activation Maps}

\begin{figure}[h]
            \centering
            \begin{subfigure}[t]{0.45\textwidth}
                \centering
                \includegraphics[width=\textwidth]{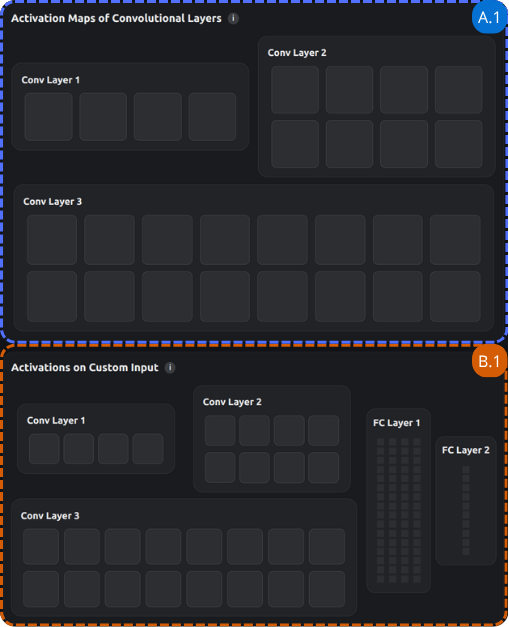}
                \caption{System interface at initialization, prior to model training and user input.}
                \label{fig:activation-maps-off}
            \end{subfigure}\hfill
            \begin{subfigure}[t]{0.45\textwidth}
                \centering
                \includegraphics[width=\textwidth]{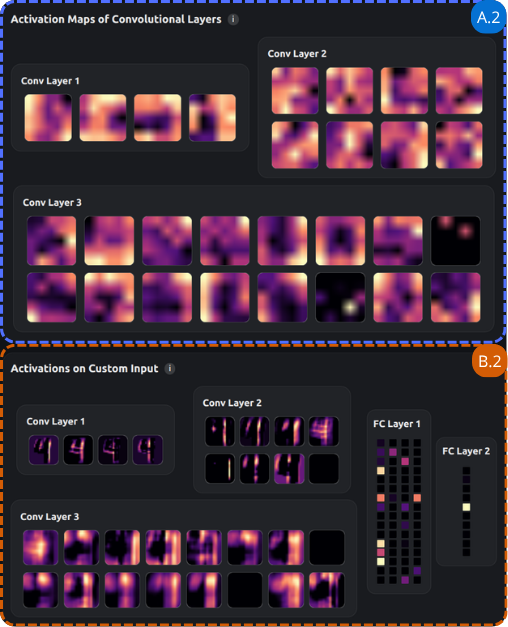}
                \caption{Populated activation maps during a paused training state, also illustrating network responses to custom user input.}
                \label{fig:activation-maps-on}
            \end{subfigure}
            \caption{The Activation Maps module within the web interface. Figure \ref{fig:activation-maps-off} shows the base state, while Figure \ref{fig:activation-maps-on} demonstrates how the interface shows real-time kernel tracking and grounds it by visualizing forward-pass activations from user-drawn inputs.}
            \label{fig:activation-maps}
        \end{figure}

        This module is the core component of our system, realizing the holistic and interpretable view of CNN architectures that motivates our work. Figure \ref{fig:activation-maps} A, in blue, illustrates its primary feature: our novel methodology for real-time kernel visualization during model training. To achieve this, we average the 3D kernel weights across the depth axis, which corresponds to the previous layer's output channels. For clarity, consider an architecture where a given layer has $C$ filters, producing an output with a depth of $C$. The subsequent layer's filters possess dimensions of $K \times K \times C$, where $K$ represents the spatial kernel size. We compute the mean across this channel dimension to yield a 2D spatial representation of the kernel.

            

        

        This spatial averaging preserves the semantic intuition of the filter's objective. Because the standard convolution operation consists of element-wise multiplication and summation, the relative influence of any pixel in the preceding layer is dictated by the magnitude of the corresponding kernel coefficients. Thus, averaging across the channel dimension captures the mean spatial interaction of the kernel. Although this aggregation is a heuristic rather than an exhaustive interpretative model (the efficacy of which is further discussed in Section \ref{findings}), it serves as a robust proxy. Crucially, it enables a generalized, visually interpretable tracking of kernel evolution during the training loop, a significant departure from the post-hoc, instance or class-dependent attribution methods prevalent in existing literature.

        Figure \ref{fig:activation-maps} B, in orange, displays the actual network activations generated in response to custom user input. This component reveals precisely how a given input excites individual neurons across all layers, including the fully connected network. These activation maps ground the theoretical intuitions derived from the real-time kernel visualizations. For instance, if the spatial averaging suggests a kernel has learned to detect diagonal edges, the user can empirically verify this by observing the corresponding feature map activate when a diagonal line is drawn on the canvas. Furthermore, this interactive visualization elucidates the effects of the network's expanding receptive field, a phenomenon that remains abstract when viewing spatial averaging in isolation. By visualizing the forward pass, users can intuitively see how minute strokes in the input space propagate to produce broader, more abstracted spatial responses in deeper layers of the architecture.

    \subsection{Metrics and Embeddings}

\begin{figure}[h]
            \centering
            \begin{subfigure}[t]{0.45\textwidth}
                \centering
                \includegraphics[width=\textwidth]{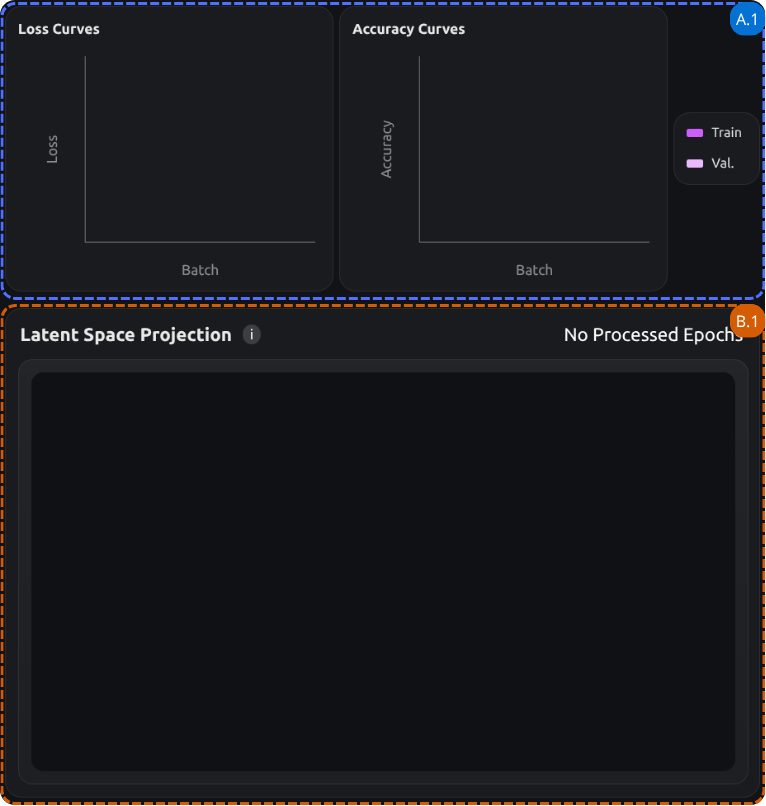}
                \caption{Initial state of the training curves and UMAP latent space projection prior to model training.}
                \label{fig:curves_and_latents_prior}
            \end{subfigure}\hfill
            \begin{subfigure}[t]{0.45\textwidth}
                \centering
                \includegraphics[width=\textwidth]{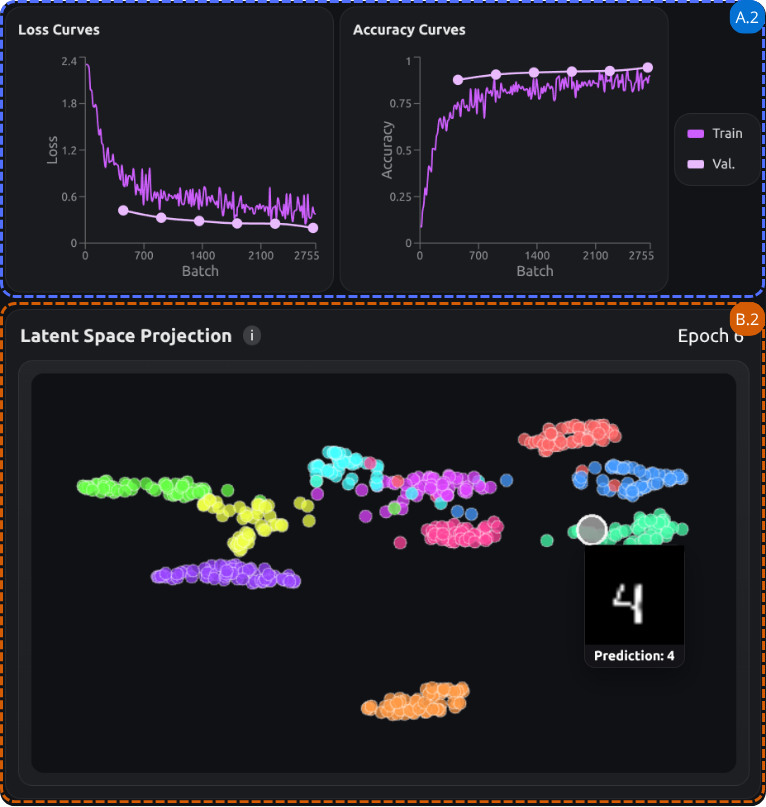}
                \caption{Populated state after training and user interaction, displaying converged metrics and the projected custom input.}
                \label{fig:curves_and_latents_after}
            \end{subfigure}
            \caption{The performance monitoring and latent space components at different stages of the user workflow. Figure \ref{fig:curves_and_latents_prior} illustrates the baseline interface at initialization. Figure \ref{fig:curves_and_latents_after} demonstrates the active state, showing the model's learning trajectory (curves) and structured class representations (UMAP projection), alongside the real-time embedding of the user's drawn input.}
            \label{fig:curves-and-latents}
        \end{figure}

        The interface section depicted in Figure \ref{fig:curves-and-latents} features two analytical components: training progression curves, in blue, and a latent space projection, in orange. The curve component plots both loss and accuracy metrics across the training and validation splits. By monitoring these charts, users can track the model's convergence health in real time, develop a deeper intuition for the network's training dynamics, and intervene by pausing the process for manual early stopping when appropriate.

            
            
            

        Complementing this, the latent space visualization provides an unbiased overview of how the network internally organizes and distinguishes between different dataset classes. We map the high-dimensional test set representations into a 2D space using UMAP \cite{mcinnes2020umapuniformmanifoldapproximation}. UMAP was selected primarily for its ability to preserve the global topological structure of the data, which is essential for generating coherent and interpretable cluster visualizations. Furthermore, as illustrated in Figure \ref{fig:curves_and_latents_after}, the system dynamically projects the user custom input directly onto this latent space (denoted by the prominent gray node). This interactive feature bridges the gap between individual inputs and global model behavior, allowing users to instantly evaluate how the network contextualizes their specific input relative to the learned data distribution.

\section{Findings} \label{findings}

    Our interface reveals several critical insights into the neural network's behavior during the training process. By visualizing the model in real-time, users can observe distinct updating patterns across different convolutional layers. Notably, filters within the deeper layers exhibit more drastic weight adjustments compared to those in earlier layers, a phenomenon consistent with the larger gradient updates typical of backpropagation in deep architectures. Furthermore, filters in the early layers converge significantly faster. This rapid convergence aligns with their role in extracting fundamental, low-level features, whereas deeper layers require continuous adaptation and refinement to capture increasingly complex, high-level representations. The primary novelty and richness of our work lie precisely in making these dynamic training processes visibly observable to the user.

\begin{figure}[h]
        \centering
        \begin{subfigure}[t]{0.45\textwidth}
            \centering
            \includegraphics[width=\textwidth]{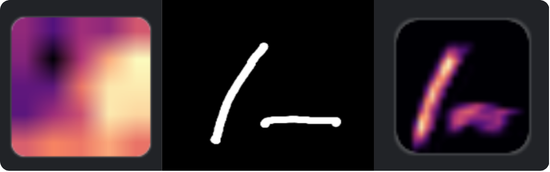}
            \caption{(Left) A filter from the first convolutional layer sensitive to vertical and right-diagonal inputs. (Middle) A user-drawn input consisting of a right-diagonal line and a horizontal line. (Right) The resulting convolution, demonstrating strong activation along the diagonal segment and a minimal response to the horizontal line.}
            \label{fig:diagonal-filter-first}
        \end{subfigure}\hfill
        \begin{subfigure}[t]{0.45\textwidth}
            \centering
            \includegraphics[width=\textwidth]{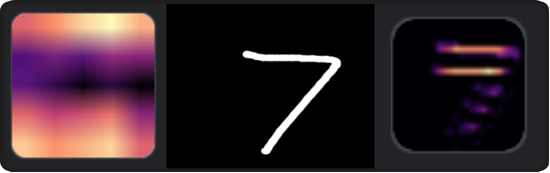}
            \caption{(Left) A first-layer convolutional filter tuned to detect the borders of horizontal lines. (Middle) A user-drawn digit "7". (Right) The corresponding activation map, highlighting strong kernel responses along the edges of the digit's top horizontal stroke, with negligible activation along its diagonal segment.}
            \label{fig:horizontal-border-filter}
        \end{subfigure}
    
        \vspace{1.5em}
    
        \begin{subfigure}[t]{0.45\textwidth}
            \centering
            \includegraphics[width=\textwidth]{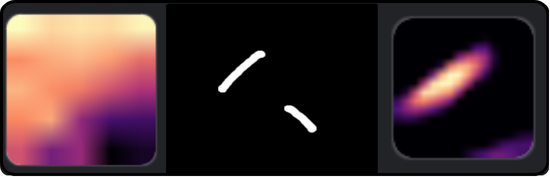}
            \caption{(Left) A third-layer convolutional filter tuned to detect right-diagonal inputs. (Middle) A user-drawn input consisting of short right- and left-diagonal strokes. (Right) The resulting activation map. This demonstrates both enhanced feature selectivity, showing strong activation exclusively on the right-diagonal segment, and the effect of a larger receptive field, where a small input stroke generates a broadly distributed activation at a lower spatial resolution.}
            \label{fig:diagonal-filter-third}
        \end{subfigure}\hfill
        \begin{subfigure}[t]{0.45\textwidth}
            \centering
            \includegraphics[width=\textwidth]{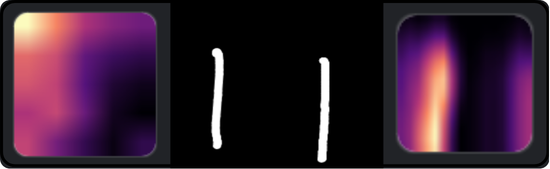}
            \caption{(Left) A third-layer convolutional filter tuned to detect vertical features within a localized sub-region of the input. (Middle) A user-drawn input containing two similar vertical lines, positioned on the left and right. (Right) The resulting activation map, exhibiting strong activation exclusively for the left-hand line. This position-dependent response lets us visualize how the network's bounded receptive fields give rise to higher-level spatial localization.}
            \label{fig:vertical-region}
        \end{subfigure}
    
        \vspace{1.5em}
    
        \begin{subfigure}[t]{0.45\textwidth}
            \centering
            \includegraphics[width=\textwidth]{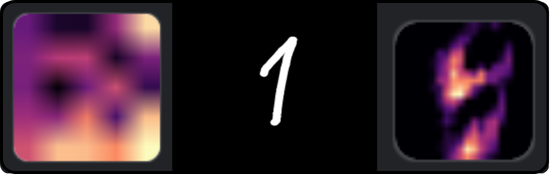}
            \caption{(Left) A second-layer convolutional filter exhibiting a visually unintuitive feature pattern. (Middle) A user-drawn digit "1". (Right) The corresponding activation map, showing a complex response pattern capturing abstract representations that lack a straightforward, human-interpretable mapping to the original input.}
            \label{fig:undefined-map}
        \end{subfigure}
    
        \caption{Visualizing kernel activations and feature extractions across different layers in response to user-drawn inputs. The underlying architecture was a Convolutional Neural Network (CNN) comprising three convolutional layers and two fully connected layers, trained on the MNIST dataset \cite{726791} for two epochs.}
        \label{fig:all-filters-grid}
    \end{figure}

    Beyond training dynamics, the interface facilitates direct visual comparisons between the learned kernels and their resulting feature map activations, allowing users to empirically observe the kernels' functional roles. While not every kernel pattern maps intuitively to a distinct input feature, our tool successfully surfaces several compelling examples where this visual relationship is remarkably clear. We illustrate both successful and unsuccessful instances in Figure \ref{fig:all-filters-grid}.

    To facilitate a broader assessment of model interpretability, we present a cross-layer grid of digit representations (see Appendix \ref{digit-grid}). This grid highlights four randomly selected kernels from each of the first three convolutional layers of a CNN trained on the MNIST dataset \cite{726791} for two epochs. The objective is to provide users with a more comprehensive and fair overview of kernel morphology - the novelty our system provides - and how these kernels activate in response to a user-drawn input. Finally, for completeness, we provide an overview of the full interface outputs for models trained on additional datasets in Appendix \ref{other-datasets}. The resulting interpretations are analogous to our primary findings, adapting naturally to the specific characteristics and complexity of each dataset - for instance, certain filters in the CIFAR-10 \cite{Krizhevsky2009LearningML} model capture texture.
    
    \subsection{User Study}

        To evaluate the platform from an external perspective, we conducted an exploratory user study. Rather than a rigorous quantitative assessment, this study was designed to gather subjective insights into the user experience and the tool's educational value. To maximize participation, we kept the survey concise, consisting of three questions. All questions were ratings from 1 to 5 and included an optional open-ended comment section for qualitative feedback. A total of 8 participants completed the study. The questions, their underlying motivations, and the corresponding results are detailed below:

        \begin{enumerate}
            \item \textbf{Usability and Interface Design:} \textit{"In terms of design layout and user interface, how easy to use and intuitive is the tool?"} (1 = \textit{very hard to use and unintuitive}, 5 = \textit{very easy to use and intuitive}).\\
        
            This question assessed whether users could intuitively navigate the platform upon first use, prior to necessarily engaging with the educational content. The average rating was 4.13 with a range of 3 to 5, indicating a generally high level of usability. Qualitative feedback suggested that while the core layout is logical and its mechanisms are clear, the high density of windows and interactions can initially be visually overwhelming and requires time to mentally process.\\
        
            \item \textbf{Holistic Visualization:} \textit{"How much did the platform help you holistically visualize how CNNs work?"} (1 = \textit{it didn't help me at all}, 5 = \textit{it helped me a great deal}).\\
        
            This evaluated the platform's ability to convey the overall operation of a CNN, including how it processes data and learns across all phases of training. The average score was 4.25 with a range of 3 to 5 again. Users noted that the tool provides a comprehensive perspective, effectively visualizing all key components. However, ratifying the usability feedback from the previous question, some users mentioned that the sheer volume of concurrent information and interactive elements could be slightly distracting.\\
        
            \item \textbf{Specific Understanding and Intuition:} \textit{"How much did the platform help you gain understanding and intuition about how CNNs work?"} (1 = \textit{it didn't help me at all}, 5 = \textit{it helped me a great deal}).\\
        
            Targeting the primary novelty of our work, this question assessed whether specific features -- such as visualizing evolving kernels during training and showing activation maps from custom inputs -- improved the users' deep intuition of CNN mechanics. This question received the highest average rating of 4.50, with a range of 3 to 5 yet again. Qualitative comments were largely enthusiastic though, with several participants stating they wished they had access to such a tool when first learning about CNNs, as it successfully clarified abstract concepts. One dissenting comment noted that while the visualizations were aesthetically pleasing, they did not yield new personal insights for that specific user.\\
        \end{enumerate}
        
        Overall, the feedback provided by the users was positive. Participants found the platform intuitive to navigate and effective for building both a comprehensive and detailed mental model of CNNs. These preliminary results suggest that the tool successfully achieves its goal of demystifying convolutional neural networks, positioning it as a valuable educational resource for students and practitioners seeking to develop a holistic intuition for how these models train and make predictions.
        
\section{Conclusion}

    Deep learning models often operate as "black boxes," making tools for visual interpretation essential for both educational clarity and model analysis. Our SeeNN Visualizer addresses this challenge by providing users with a comprehensive understanding of Convolutional Neural Network (CNN) architectures, facilitating real-time model interaction and monitoring through a web interface. The platform incorporates several control mechanisms to examine model behavior: users can select diverse training datasets to observe variation in learned kernels, adjust structural hyperparameters such as filter count and kernel size to analyze their effect on training dynamics, and supply custom inputs to evaluate real-time activation responses. To further support dynamic training analysis, the core novelty of our work, the interface incorporates activation maps that update with changing network parameters. Finally, it also includes loss curves for training and validation metrics, and latent space projections to illuminate internal feature representations that are updated every epoch.

    Since the goal of our tool is to make the model training and behaviour more interpretable by providing interactive visual tools, we have also mentioned some insights that can be gained using our tool. For example, by exposing real-time layer updates, the interface clearly demonstrates that early convolutional layers rapidly converge on fundamental low-level features, while deeper layers undergo larger, continuous weight adjustments driven by backpropagation to capture complex features. Carefully designed and validated through a user study, our work advances the boundaries of interpretability for CNNs, narrowing the transparency gap with MLPs. Ultimately, SeeNN-Visualizer serves as an interactive sandbox for users to build a deep, intuitive understanding of how these networks operate.
    
    \subsection{Limitations and Future Work}

    Although the SeeNN Visualizer offers an interactive interface for exploring CNN training dynamics, it has several limitations. As noted in Section \ref{findings}, the generated activation maps do not always exhibit an intuitive correlation with the patterns triggered by custom inputs. Furthermore, our current implementation employs only a single representation method for convolutional layers: mean aggregation. Visualizing the evolution of individual channels would yield more fine-grained insights into the training process. Future work could also explore the development of saliency maps over time, enabling users to track how the specific regions driving model decisions shift as performance improves. Finally, allowing users to manually edit learned kernels and perform inference with modified parameters would provide direct feedback on the exact features the model targets. Together, these enhancements would expand the tool's exploratory capabilities, granting users finer control over model analysis and fostering a deeper intuition into the internal mechanics of CNN optimization.

    \subsection{Ethical Statement and AI Usage Declaration}

        This work does not present any specific ethical implications. To ensure transparency and reproducibility, all datasets utilized in this study are publicly available, and the underlying code has been open-sourced. Additionally, a live web interface has been deployed for public testing, although the link to this platform can only be provided in a non-anonymized version of this manuscript.

        During the preparation of this work, the authors utilized Gemini 3.1 \cite{GoogleDeepMind2026Gemini31} and Claude Opus 4.8 \cite{Anthropic2026ClaudeOpus48} to assist with code writing, and to review and restructure portions of the text. All core concepts and ideas, initial implementations, and text drafts were conceived and executed solely by the authors. Furthermore, all AI-assisted outputs were rigorously reviewed, edited, and validated by the authors to produce the final manuscript.

\newpage

\bibliographystyle{ACM-Reference-Format}
\bibliography{sample-base}

\newpage
\appendix

\section{Digit Grid} \label{digit-grid}

\begin{figure}[H]
    \center
    \includegraphics[width=0.92\textwidth]{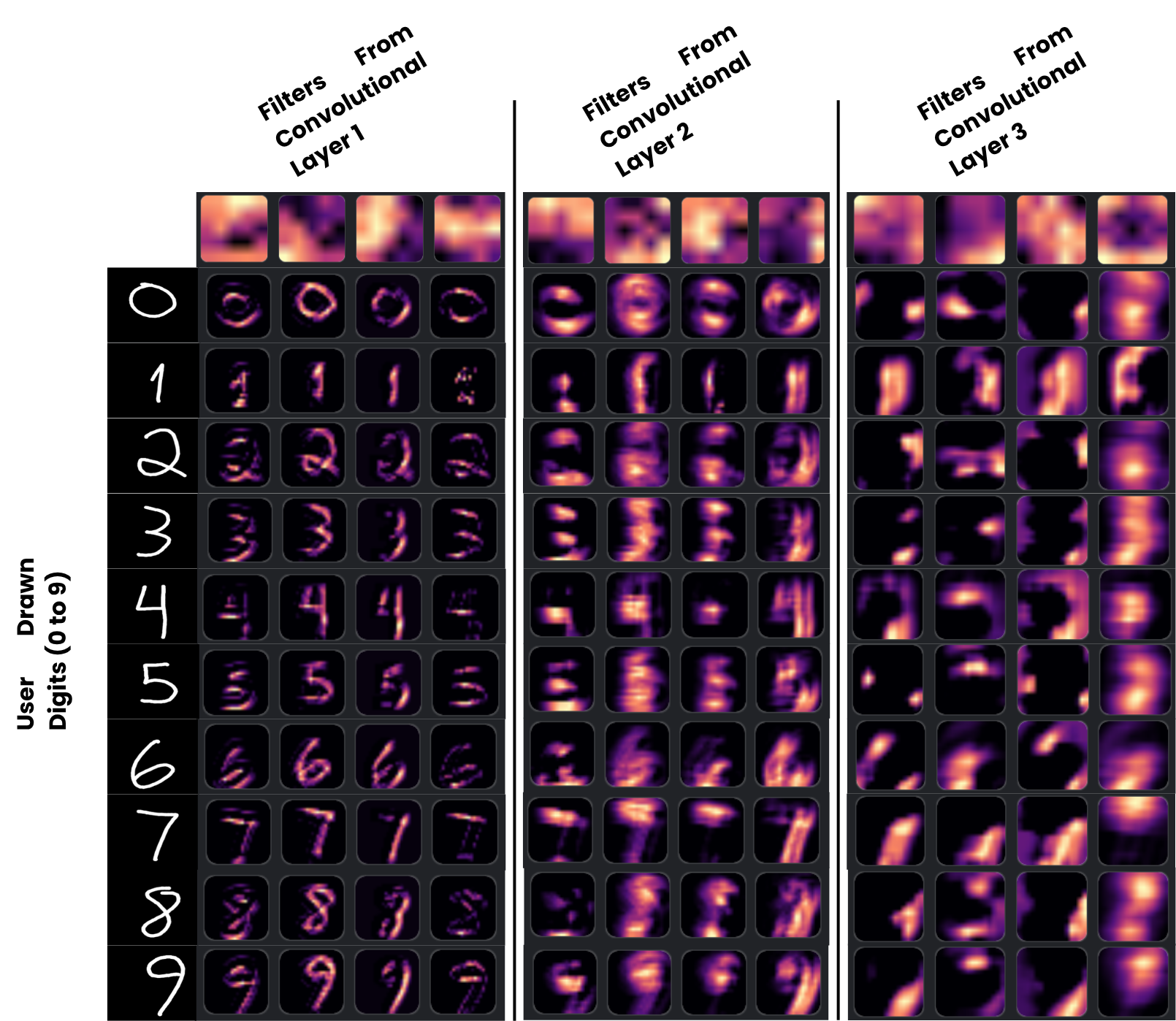}
    \caption{A cross-layer grid visualizing kernel activations in response to a user-drawn digit for a Convolutional Neural Network trained on MNIST \cite{726791}. The grid displays four randomly selected kernels from each of the first three convolutional layers. This visualization provides a representative overview of kernel morphology and also illustrates how different layers extract features from the user's input.}
    \label{fig:digit-grid}
\end{figure}

\newpage

\section{Other Datasets Examples} \label{other-datasets}

    \begin{figure}[h]
        \centering
        \begin{subfigure}[t]{0.48\textwidth}
            \centering
            \includegraphics[width=\textwidth]{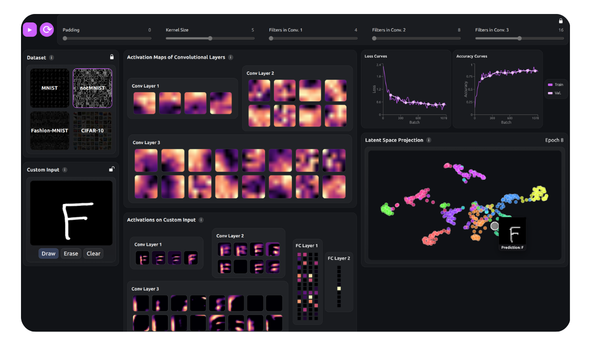}
            \caption{notMNIST (8 epochs). The model achieves $\sim$80\% validation accuracy with clear cluster separation. A custom input is predicted correctly, and its latent space projection is positioned accurately near the "E" and "F" clusters.}
            \label{fig:notmnist-example}
        \end{subfigure}\hfill
        \begin{subfigure}[t]{0.48\textwidth}
            \centering
            \includegraphics[width=\textwidth]{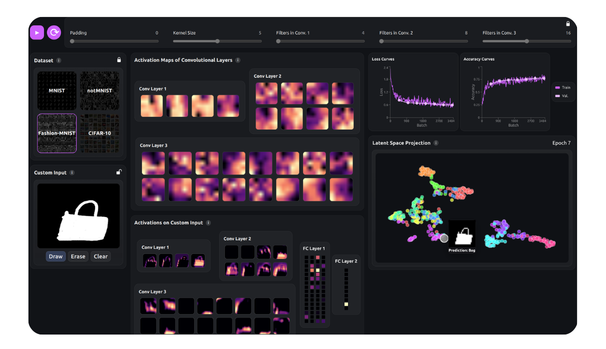}
            \caption{Fashion-MNIST (7 epochs). Similar to notMNIST, the model yields $\sim$80\% validation accuracy with distinct cluster boundaries. The custom input is correctly classified and appropriately projected near the "bag" cluster.}
            \label{fig:fashionmnist-example}
        \end{subfigure}
    
        \vspace{1.5em}
    
        \begin{subfigure}[t]{0.48\textwidth}
            \centering
            \includegraphics[width=\textwidth]{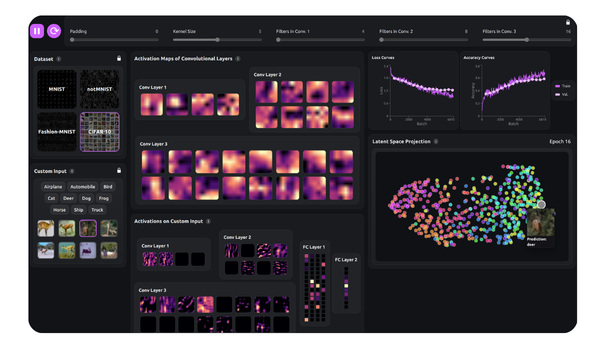}
            \caption{CIFAR-10 (16 epochs). Validation accuracy drops to $\sim$58\% with less clear cluster separation, reflecting the dataset's complexity for a shallow, narrow network. Because our tool prioritizes interpretability over raw classification performance, this is expected. While the custom input is predicted correctly, its latent projection is less distinct.}
            \label{fig:cifar10-example}
        \end{subfigure}
    
        \caption{Pipeline evaluations across diverse datasets. Examples demonstrating the tool's learnt kernels and their activations for a custom input, as well as test set latent space projections on notMNIST \cite{bulatov2011notmnist}, Fashion-MNIST \cite{xiao2017fashionmnistnovelimagedataset}, and CIFAR-10 \cite{Krizhevsky2009LearningML}.}
        \label{fig:other-dataset-examples}
    \end{figure}

\end{document}